\documentclass[aps,prd,reprint,twocolumn,superscriptaddress,nofootinbib,
nolongbibliography,floatfix]{revtex4-2}

\usepackage{amsmath,amssymb,amsfonts}
\usepackage{bm}
\usepackage{graphicx}

\pdfoutput=1

\usepackage{booktabs}
\usepackage[colorlinks=true,linkcolor=blue,citecolor=blue,urlcolor=blue]{hyperref}
\usepackage{orcidlink}

\newcommand{\lp}{\ell_{\rm P}}
\newcommand{\dd}{\mathrm{d}}
\newcommand{\GB}{\mathcal{G}}
\newcommand{\Mcal}{\mathcal{M}}
\newcommand{\Ncal}{\mathcal{N}}
\usepackage{amsthm}
\newtheorem{lemma}{Lemma}
\newtheorem{proposition}{Proposition}
\newtheorem{conjecture}{Conjecture}

\begin{document}

\title{Conditions for quantization of the Gauss-Bonnet coupling in four-dimensional
gravity}

\author{Stylianos A.\ Tsilioukas\,\orcidlink{0009-0003-3051-3405}}
\email{tsilioukas@sch.gr}
\affiliation{Institute for Astronomy, Astrophysics, Space Applications and
Remote Sensing, National Observatory of Athens, 15236 Penteli, Greece}

\author{Emmanuel N. Saridakis\,\orcidlink{0000-0003-1500-0874}}
\email{msaridak@noa.gr}
\affiliation{Institute for Astronomy, Astrophysics, Space Applications and
Remote Sensing, National Observatory of Athens, 15236 Penteli, Greece}
 \affiliation{Departamento de Matem\'{a}ticas, Universidad Cat\'{o}lica del
  Norte, Avda. Angamos 0610, Casilla 1280, Antofagasta, Chile}
 \affiliation{CAS Key Laboratory for Research in Galaxies and Cosmology,
School
  of Astronomy and Space Science,
  University of Science and Technology of China, Hefei 230026, China}

\begin{abstract}
The Gauss-Bonnet coupling does not affect the field equations in four dimensions, but
it contributes to the entropy of a horizon a term proportional to its Euler
characteristic. We examine whether the value of the coupling can be fixed by the
index of the inclusion that relates the horizon algebras before and after the
addition of a handle. Within unitary modular theories, the requirement that all
handles have the same cost selects pointed theories with a finite abelian group
$\Gamma$. If the relative normalization of the traces contains no additional
independent Euler term and the matching value is assigned to the coupling, the
conjecture gives $|\alpha|=(\lp^2/4\pi)\log|\Gamma|$ at the scale of the transition,
since the coupling runs. We construct a model with a type II trace in which the
relation is exact, although the theory that carries the index is a spectator. Neither
the stationarity of the action nor the thermodynamics of local degrees of freedom
fixes the coupling.  For isolated horizons in loop quantum gravity, the abelian state
count gives the required integer if the Chern-Simons level is a fixed coupling,
independent of the area and topology.  Finally, a black-hole merger changes the
Euler characteristic as a
handle does, but the abelian state count assigns to it a different cost, and thus
mergers provide an independent theoretical test of the microscopic origin of the
Gauss-Bonnet entropy.
\end{abstract}

\maketitle

%=====================================================================
\section{Introduction}
\label{sec:intro}
%=====================================================================

In four dimensions the Gauss-Bonnet (GB) invariant is the Euler density, and thus its
addition to the Einstein-Hilbert action does not affect the field equations. As a
result, the classical tests of gravity, including the direct detection of
gravitational waves from merging black
holes~\cite{Will:2014kxa,LIGOScientific:2016aoc}, do not give information about its
coupling. Nevertheless, the GB term contributes to the Wald entropy of a
horizon~\cite{Wald:1993nt,Jacobson:1993xs}, by an amount proportional to the coupling
and to the Euler characteristic of the horizon cross-section, and thus the second law
in black-hole mergers can bound the
coupling~\cite{Chakravarti:2022zeq,Chakravarti:2024ncc}. Since general relativity is
nonrenormalizable~\cite{tHooft:1974bx,Goroff:1985th}, the entropy of black
holes~\cite{Bekenstein:1973ur,Hawking:1975vcx,Bardeen:1973gs} constitutes a key
result that proposals for a quantum theory of gravity have to
reproduce~\cite{Strominger:1996sh,Maldacena:1997re,Rovelli:1996dv,Ashtekar:1997yu,
Weinberg:1980gg,Reuter:1996cp}. Moreover, the derivation of the Einstein equation
from the thermodynamics of
horizons~\cite{Jacobson:1995ab,Padmanabhan:2009vy,Verlinde:2010hp} suggests that this
entropy could be more fundamental than the metric, while the correspondence between
gravity and thermodynamics has recently been extended to generic dynamical
spacetimes~\cite{Shajiee:2025cxl,Shajiee:2026who,Shajiee:2026pbf}.

The same coupling appears in cosmology. Although the $\Lambda$CDM paradigm fits the
cosmic microwave background well~\cite{Planck:2018vyg}, it faces the cosmological
constant problem~\cite{Weinberg:1988cp} and various phenomenological
tensions~\cite{Riess:2021jrx,DiValentino:2020zio,CosmoVerseNetwork:2025alb}, while
recent observations indicate a possible dynamical dark energy~\cite{DESI:2025zgx}. In
order to alleviate these issues one can follow the gravity-thermodynamics
conjecture~\cite{Cai:2005ra} and replace the area law by a generalized horizon
entropy \
\cite{Anagnostopoulos:2020ctz,Lymperis:2021qty,Basilakos:2023kvk,Basilakos:2025wwu,
Luciano:2026ufu,Basilakos:2026atu} (for a review see
\cite{Saridakis:2026vxo}). In particular, through the GB entropy contribution,
topology changes due to spacetime foam or black-hole formation and mergers induce an
effective dark energy sector of topological
origin~\cite{Tsilioukas:2023tdw,Tsilioukas:2024seh,
Anagnostopoulos:2025tax},
which can alleviate the $H_0$ and $S_8$ tensions
simultaneously~\cite{Petronikolou:2025mlm,Tsilioukas:2026gvy}.
Here $H_0$ is the present Hubble parameter and $S_8=\sigma_8\sqrt{\Omega_m/0.3}$,
where $\Omega_m$ is the present matter density parameter and $\sigma_8$ is the
root-mean-square linear matter-density fluctuation on scales of $8h^{-1}\,{\rm Mpc}$,
with $h=H_0/(100\,{\rm km\,s^{-1}\,Mpc^{-1}})$.
However, in all these
models the GB coupling is a free parameter.

One direction towards determining its value is offered by the algebraic approach to
quantum gravity. The algebra of observables of a subregion is of type III$_1$ at
leading order in the semiclassical expansion, and it becomes of type II once the
gravitational constraint is imposed. In this way one obtains a trace and a finite
entropy, however only up to an additive
constant~\cite{Leutheusser:2021qhd,Witten:2021unn,
Chandrasekaran:2022cip}. In a companion paper~\cite{paperA} it was shown, under three
hypotheses, that this constant is the GB part of the Wald entropy, and that it enters
through the normalization of the trace while the state remains unchanged. In
agreement with this picture, it was shown independently that the GB term does not
contribute to the symplectic form of the theory~\cite{Liska:2026gb}. Nevertheless,
the GB coupling remains free.

Constants of this kind are related to the logarithm of an index in several areas of
physics, namely in the topological entanglement entropy of ordered phases of
matter~\cite{Kitaev:2005dm,Levin:2006zz}, in the statistical dimension of a
superselection sector~\cite{Longo:1989tt,Longo:1990zp} and in the entropic order
parameters of gauge theories~\cite{Casini:2020rgj}. Therefore, one could  conjecture
that the same holds in gravity. If the algebras before and after the addition of a
handle are related by an inclusion, the magnitude of the change of the topological
entropy would be one half of the logarithm of the index of this inclusion. The GB
coupling would then be a property of the microscopic theory, and not a free
parameter.

In this work we investigate when this conjecture can hold. The first condition
concerns the trace, whose relative normalization must not contain an additional
independent Euler term. The second condition concerns the theory on the horizon. We
construct explicitly the inclusion corresponding to a handle for a finite gauge
theory added to Jackiw-Teitelboim gravity without interacting with it. Within unitary
modular theories, if all handles have the same cost, the coupling belongs to a
discrete set labelled by an integer. Finally, since the coupling runs with the Euler
coefficient of the trace anomaly, the comparison with the index must be made at the
scale of the transition.

On the other hand, neither the stationarity of the action under changes of
topology~\cite{Paschalis:2026qum}, nor the thermodynamics of local degrees of
freedom~\cite{Chiba:2026prx} fixes the coupling. Furthermore, for isolated horizons
in loop quantum gravity the cost of a handle depends on whether the level of the
Chern-Simons theory is an independent coupling or is determined by the area. Hence,
the quantization of the GB coupling in four-dimensional gravity is not established by
our analysis. Nevertheless, the conjecture can in principle be tested, since a merger
of two spherical horizons into one changes the Euler characteristic exactly as a
handle does, while the entropy that it costs can be different.

The manuscript is organized as follows. In Sec.~\ref{sec:topent} we formulate the
conjecture and examine the running of the coupling. In Sec.~\ref{sec:index} we study
the index of a handle and extract the allowed values of the coupling, while in
Sec.~\ref{sec:gravity} we examine the implications for isolated horizons, black-hole
mergers, holography and cosmology. Finally, Sec.~\ref{sec:conclusions} is devoted to
the conclusions, while the technical details are given in the Appendices.

%=====================================================================
\section{The topological entropy and its running}
\label{sec:topent}
%=====================================================================

In this section we formulate the relation between the GB coupling and an index, and
we examine at which scale, and for which quantity, such a relation can hold.

\subsection{The conjecture}
\label{subsec:conjecture}

Let us consider Einstein-Gauss-Bonnet gravity in four dimensions, with Lagrangian
$\mathcal{L}=(R+\alpha\GB)/16\pi G$, where $\GB=R^2-4R_{ab}R^{ab}+R_{abcd}R^{abcd}$
is the GB invariant
and the coupling $\alpha$ has dimensions of area, while $G$ is Newton's constant. We
use units
$\hbar=c=1$, and thus $\lp^2=G$. The Noether-charge entropy on a bifurcation surface
$\Sigma$ of area $A$ is~\cite{Wald:1993nt,Iyer:1994ys,Jacobson:1993xs}
\begin{equation}
S_W=\frac{A}{4G}+\mathcal{S}_{\rm top}\,\chi(\Sigma),
\qquad
\mathcal{S}_{\rm top}=\frac{2\pi\alpha}{G}=32\pi^2\lambda ,
\label{eq:Stop}
\end{equation}
where $\lambda=\alpha/16\pi G$ is dimensionless, and the second term arises from the
identity $\oint_\Sigma{}^{(2)}\!R\,\dd A=4\pi\chi(\Sigma)$, with ${}^{(2)}\!R$ the
intrinsic scalar curvature of $\Sigma$.    For horizons that are not
stationary one needs a more general definition of the
entropy~\cite{Shajiee:2026noether}. Here we compare only stationary cross-sections,
before and after a transition.

In the companion paper~\cite{paperA} it was shown that the topological term resides
in the normalization of the trace. In particular, let
$\hat{\Mcal}_\Sigma=\Mcal_\Sigma\rtimes_\sigma\mathbb{R}$ be the crossed product of
the algebra of the horizon exterior with its modular flow. We assume that (i)
$\Mcal_\Sigma$ is of type III$_1$ and its modular flow is the geometric boost, (ii)
the algebraic entropy agrees with the replica one, including the additive constant,
and (iii) $\hat{\Mcal}_\Sigma$ is a factor for every fixed topology, while the
algebra
in which different topologies are compared is decomposable over $\chi$, namely it
contains no operator that changes the topology. Under these hypotheses one obtains
\begin{equation}
\mathrm{Tr}_\Sigma=e^{\,\mathcal{S}_{\rm top}\chi(\Sigma)}\,\mathrm{Tr}_0 ,
\label{eq:H1}
\end{equation}
where $\mathrm{Tr}_0$ does not depend on the topology. If a trace is multiplied by a
constant $c$, the density matrix of the same state is divided by $c$, and hence the
entropy is shifted by $\log c$, while the modular flow and all the expectation values
remain the same. Moreover, the GB term does not contribute to the presymplectic form,
provided that the boundary of the subregion is completed in the way that the Euler
action requires~\cite{paperA,Liska:2026gb}.

The form of this normalization is not arbitrary, since locality, additivity and
invariance under deformations allow only a multiple of the Euler
characteristic~\cite{paperA}. What remains open is the value of the multiple, namely
of $\mathcal{S}_{\rm top}$.

A handle on the cross-section gives $\Delta\chi=\chi(\Sigma')-\chi(\Sigma)=-2$. In
order to isolate the effect of the topology, we compare $\Sigma$ and $\Sigma'$ at
equal area and for the same matter data $\psi$, and we define
\begin{equation}
\Delta S_{\rm E}\equiv\Delta S_{\rm gen}\big|_{A,\psi}-\Delta S_{\rm other}
=\mathcal{S}_{\rm top}(\mu)\,\Delta\chi ,
\label{eq:Stopinv}
\end{equation}
where $S_{\rm gen}$ is the generalized entropy and $\Delta S_{\rm other}$ contains
the dependence    on the shape, on the moduli and
on the number of components, which in general does not cancel at equal area. The
coefficient in Eq.~\eqref{eq:Stopinv} depends on the inverse size $\mu$ of the
cross-section, since the quantum fields contribute to the Euler term too. Thus, one
has
\begin{equation}
\mathcal{S}_{\rm top}(\mu)=32\pi^2\lambda(\nu)+\mathcal{S}_{\rm top}^{\rm
matt}(\mu,\nu) ,
\label{eq:Stopdecomp}
\end{equation}
where $\mathcal{S}_{\rm top}^{\rm matt}$ is the matter contribution, $\nu$ is the
subtraction point and the sum does not depend on it.     If
$\mu_\star$ denotes the physical scale at which the transition takes place, we can
now state the conjecture.

\begin{conjecture}
\label{conj:main}
Let the microscopic theory assign to the transition $\Sigma\to\Sigma'$ an inclusion
of factors $\Ncal\subset\Mcal$ with finite index, together with a relative
normalization of the traces that contains no additional independent Euler term. Then
\begin{equation}
|\mathcal{S}_{\rm top}(\mu_\star)\,\Delta\chi|=\log d=\tfrac12\log[\Mcal:\Ncal] ,
\label{eq:H2}
\end{equation}
where $[\Mcal:\Ncal]$ is the minimal index and $d$ is the statistical dimension of
the inclusion~\cite{Longo:1989tt,Longo:1990zp}.
\end{conjecture}

The absolute value is needed because an index is never smaller than one, while
$\mathcal{S}_{\rm top}\Delta\chi$ can have either sign. If the whole of
$\mathcal{S}_{\rm top}(\mu_\star)$ is assigned to the coupling, then for one handle
Eq.~\eqref{eq:H2} gives
\begin{equation}
|\alpha|=\frac{\lp^2}{4\pi}\log d ,
\label{eq:alphaquant}
\end{equation}
or equivalently $|\lambda|=\log d/64\pi^2$. Additionally, the index cannot take
arbitrary values, since according to the theorem of Jones~\cite{Jones1983}
\begin{equation}
[\Mcal:\Ncal]=d^2\in\left\{4\cos^2(\pi/n)\right\}_{n\geq3}\cup[4,\infty) .
\label{eq:jones}
\end{equation}
The discrete values of the coupling accumulate at
$|\alpha|/\lp^2=\log2/4\pi\simeq0.0552$. Above this value the index is continuous,
and hence Eq.~\eqref{eq:H2} by itself does not quantize the coupling. A discrete
spectrum in this range requires additional information about the theory that lives on
the horizon, which we examine in Sec.~\ref{sec:index}. Nevertheless, a value of the
coupling at the scale $\mu_\star$ corresponding to an index in one of the gaps of
Eq.~\eqref{eq:jones} would refute the conjecture, without affecting
Eq.~\eqref{eq:H1}.
It remains to determine which value of the running coupling should be compared with
the index.

\subsection{The running and the quantity to be compared}
\label{subsec:running}

The entanglement entropy of a conformal field theory across a smooth surface $\Sigma$
of size $\ell$ contains the universal
logarithm~\cite{Solodukhin:2008dh,Solodukhin:2011gn}
\begin{equation}
S\supset-\frac{a}{2\pi}\log\!\left(\frac{\ell}{\delta}\right)\oint_\Sigma{}^{(2)}
\!R\,\dd A
=-2a\,\chi(\Sigma)\log\!\left(\frac{\ell}{\delta}\right),
\label{eq:Slog}
\end{equation}
where $\delta$ is the ultraviolet cutoff and $a$ is the Euler coefficient of the
trace anomaly, in the convention in which a real scalar has
$a=1/360$~\cite{Duff:1993wm}. For a sphere in flat space this is the whole
logarithm~\cite{Casini:2011kv,Myers:2010tj}, while in general there are additional
terms that depend on the shape and, for black holes, on the zero
modes~\cite{Sen:2012dw}, which in Eq.~\eqref{eq:Stopinv} belong to $\Delta S_{\rm
other}$. The dependence on the cutoff is absorbed in the GB
coupling~\cite{Susskind:1994sm,Jacobson:1994iw}. Therefore, replacing $\delta$ by
$1/\nu$ and requiring the sum in Eq.~\eqref{eq:Stopdecomp} to be independent of
$\nu$, one obtains
\begin{equation}
\frac{\dd\lambda}{\dd\log\nu}=\frac{a_{\rm eff}(\nu)}{16\pi^2},
\label{eq:betalambda}
\end{equation}
where $a_{\rm eff}(\nu)$ includes only the fields that are active at the scale $\nu$.

Although the subtraction point disappears from the sum, the physical size of the
horizon does not. For a cross-section of inverse size $\mu<\mu_\star$, in the
leading-logarithmic approximation we find
\begin{align}
\mathcal{S}_{\rm top}(\mu)&=\mathcal{S}_{\rm top}(\mu_\star)-R , \nonumber\\
R&=2\int_\mu^{\mu_\star}\!a_{\rm eff}(\mu')\,\dd\log\mu' .
\label{eq:Rdef}
\end{align}
Hence, the topological entropy consists of a matching value $\mathcal{S}_{\rm
top}(\mu_\star)$, which the low-energy theory cannot determine, and of a logarithm
$R$, which is calculable once the spectrum is known. The same separation appears in
Jackiw-Teitelboim gravity coupled to matter, where the boundary algebra is a type
II$_\infty$ factor~\cite{Penington:2023dql,Kolchmeyer:2023gwa},
and for conformal
matter of central charge $c$ the trace anomaly gives
$S_0(\mu)=S_0(\mu_\star)+(c/6)\log(\mu_\star/\mu)$.   Note that here $S_0$ plays the
role of $\mathcal{S}_{\rm top}$ in two dimensions.

For the illustrative spectrum of Appendix~\ref{app:spectrum}, which contains the
fields of the Standard Model and the graviton, with $\mu_\star$ at the Planck mass
and $\mu$ at the Hubble scale, we obtain $R\simeq609$, or $R\simeq279$ if the
contribution of the graviton is omitted. Moreover, the photon alone contributes
$2a\simeq0.34$ per e-fold at arbitrarily low energies. On the other hand, for $d=2$
Eq.~\eqref{eq:H2} requires $|\mathcal{S}_{\rm
top}(\mu_\star)|=\frac12\log2\simeq0.35$. If this value were imposed at the Hubble
scale, the matching value and the logarithm would have to cancel to about one part in
$1.8\times10^3$. An index does not run, and thus it can be compared only with the
matching value.

Let us consider two candidate theories with indices $d_1^2$ and $d_2^2$, which have
the same light fields, thresholds, transition scale and sign of $\mathcal{S}_{\rm
top}(\mu_\star)$. Since $R$ is common, for a handle the difference of their
coefficients is the same at every scale, namely
\begin{equation}
\left|\mathcal{S}_{\rm top}^{(1)}(\mu)-\mathcal{S}_{\rm top}^{(2)}(\mu)\right|
=\frac12\left|\log\frac{d_1}{d_2}\right| .
\label{eq:spacinginv}
\end{equation}
However, for two cross-sections of different topology in a given theory, the
logarithm multiplies $\Delta\chi$ and it does not cancel, even if the two
cross-sections have equal area. From Eqs.~\eqref{eq:Stopinv} and~\eqref{eq:Rdef} the
quantity that has to be compared with the index is
\begin{equation}
\left|\Delta S_{\rm E}+R\,\Delta\chi\right|
=\left|\mathcal{S}_{\rm top}(\mu_\star)\,\Delta\chi\right|
=\log d ,
\label{eq:samescale}
\end{equation}
where the first equality follows from the running in this approximation and only the
second one is the conjecture.  A finite shift of $\lambda$ compensated by the
corresponding shift of
$\mathcal{S}_{\rm top}^{\rm matt}$ leaves Eq.~\eqref{eq:Stopdecomp} unchanged. On the
other hand, an independent Euler term in the microscopic normalization of the traces
shifts the matching value without changing the index, and is thus excluded by the
hypotheses of Conjecture~\ref{conj:main}.

In principle, one can measure $\Delta S_{\rm E}$ at low energies and subtract the
running contribution. The required accuracy on $\mathcal{S}_{\rm top}$ is set by the
spacing of Eq.~\eqref{eq:spacinginv}, which for $d=2$ and $d=3$ is
$\frac12\log\frac32\simeq0.20$. A single undiscovered scalar lighter than about
$10^3$ GeV changes $R$ by more than this spacing, while with $2a_{\rm eff}\simeq7.9$
at high energies an uncertainty of three per cent in $\mu_\star$ has the same effect.
Hence, an infrared test requires precise knowledge of the spectrum and of the
transition scale. At the scale of the transition, where $R=0$, one needs either a
count of the microscopic states or a principle that fixes the matching value without
counting. We start with the second possibility.

\subsection{Candidate principles for the matching value}
\label{subsec:nogo}

There are three principles that one would expect to fix $\mathcal{S}_{\rm
top}(\mu_\star)$ without specifying the microscopic theory, namely the stationarity
of the action, the thermodynamics of local degrees of freedom and the existence of a
canonical trace.

In the variational calculus of Ref.~\cite{Paschalis:2026qum}, topology is varied by
inserting a small manifold with metric $\epsilon h$ and by differentiating the action
with respect to $\epsilon$. In four dimensions the Einstein-Hilbert action has no
critical points under such variations, while the GB term makes the action
discontinuous when the Euler characteristic changes. For a handle one can see both
effects explicitly.

\begin{proposition}
\label{prop:surgery}
For the connected sum with $S^1\times S^3$ the derivative of the Einstein-Hilbert
action depends on the metric of the insertion, even if the geometry outside it is
fixed. Moreover, for $\lambda\neq0$ the full action is discontinuous at $\epsilon=0$.
\end{proposition}

\begin{proof}
Let the original metric be flat near the point of insertion, and replace a ball of
radius $\sqrt{\epsilon}$ by $B=(S^1\times S^3)\setminus D^4$ with metric $\epsilon
h$, where $h$ is flat near the boundary of $B$. Since $\int R\,\dd V$ scales as
$\epsilon$, the change of the Euclidean action satisfies
\begin{equation}
\frac{\Delta I}{\epsilon}=-\frac{1}{16\pi G}\int_B R[h]\,\dd V_h
-\frac{32\pi^2\lambda\,\Delta\chi}{\epsilon}+O(\epsilon) ,
\label{eq:R7}
\end{equation}
where the last term is due to a possible cosmological constant. Let $h$ contain a
cylinder with cross-section $S^3$ of radius $r$ and scalar curvature $6/r^2$.
Increasing its length by $\Delta\ell$ changes the first term by $-3\pi
r\,\Delta\ell/4G$, while $\Delta\chi=-2$ remains the same. Finally, the second term
diverges for $\epsilon\to0$.
\end{proof}

Hence, a finite derivative cannot compensate a finite jump. The GB term counts the
handles, and it is insensitive to their size.

The second principle is the equilibrium thermodynamics of $N\propto A/\lp^2$ local
degrees of freedom, as assumed in the derivations of the field
equations~\cite{Jacobson:1995ab,Padmanabhan:2009vy}. In the framework
of~\cite{Chiba:2026prx} an equilibrium state is characterized by the densities of
additive observables, and for local interactions a handle modifies only a bounded
region. Therefore, away from phase coexistence it does not affect these densities in
the limit of large $N$, as we show in Appendix~\ref{app:thermal}, and thermodynamics
does not constrain a term of order $N^0$.

Such a term need not be quantized. Let us consider a triangulation of $\Sigma$ with
$N$ vertices of degree $k_v\leq b$, and let us place on every vertex $b$ decoupled
two-level systems, $k_v$ of them with energy gap $E_1$ and the remaining ones with
gap $E_2$. Since $\sum_vk_v=6(N-\chi)$, the thermal entropy is
\begin{equation}
S=N\left[6s_1+(b-6)s_2\right]-6\chi\,(s_1-s_2) ,
\label{eq:product}
\end{equation}
where $s_1$ and $s_2$ are the entropies of one system of each kind. Although this
state has no correlations at all, its entropy contains an Euler term, with a
coefficient that has either sign and varies continuously with the temperature. Hence,
an Euler term in the entropy does not imply topological order~\cite{Wen:1990niu}.

The third principle is the existence of a canonical trace. In a type I factor, as
obtained in the quantization of gravity on null cones~\cite{Chandra:2026cone}, the
cost of a handle is $\log[D_{g+1}(A)/D_g(A)]$, where $D_g(A)$ is the dimension of the
space of states of area $A$ and genus $g$. The ratio is an integer only if
$D_{g+1}=mD_g$, namely if a multiplicity factorizes, while if the algebra is
constructed as a limit of finite-dimensional ones the subtraction depends on the
embeddings~\cite{Akers:2026limit}. On the other hand, in a type II$_1$ algebra the
condition $\mathrm{Tr}\,\mathbf{1}=1$ is canonical~\cite{Chandrasekaran:2022cip},
however it is imposed for each topology separately, and thus it does not provide the
relative normalization. Traces that are fixed by the geometry do exist in the index
theory of coverings and foliations~\cite{Atiyah1976,Connes1982}, but these theorems
hold on a fixed manifold.

Finally, the corner symplectic form of the GB term pairs the normal connection of
$\Sigma$ with the intrinsic one~\cite{paperA}, before the completion of the boundary
discussed in Sec.~\ref{subsec:conjecture}. If one quantizes this pairing as a compact
abelian BF theory, its level is $k=|\alpha|/G$ and the cost of a handle is $2\log k$.
On the other hand, the left-hand side of Eq.~\eqref{eq:H2}, with the matching value
assigned to the coupling, is equal to $4\pi k$, and the two are not equal for any
positive integer $k$. Thus, this construction does not reproduce Eq.~\eqref{eq:H2}.

%=====================================================================
\section{The index of a handle}
\label{sec:index}
%=====================================================================

In this section we consider independent theories on the cross-section for which both
sides of  Eq.~\eqref{eq:H2}  can be calculated. We start from a lattice formulation,
where the traces are finite sums, and construct the corresponding inclusion
explicitly.

\subsection{The Euler weight of a lattice theory}
\label{subsec:lattice}

A two-dimensional topological field theory with a one-dimensional space of states on
the circle assigns to a closed connected surface the weight $e^{S_0\chi}$, and every
real $S_0$ is consistent with gluing. This is exactly the freedom of the constant
$S_0$ in Jackiw-Teitelboim gravity. For instance, for $S_0=0.1$ Eq.~\eqref{eq:H2}
would require for a handle an inclusion of index $e^{4S_0}\simeq1.49$, which is
forbidden by Eq.~\eqref{eq:jones}.

Let us consider the lattice formulation of these theories~\cite{FHK:1994}, in which a
closed oriented surface is divided into cells with $V$ vertices, $E$ edges and $F$
faces, and the variables on the edges take values in a matrix algebra $M_n$. Every
face contributes the trace $t\,\mathrm{Tr}_n$, where $\mathrm{Tr}_n$ is the usual
trace of $n\times n$ matrices and $t>0$ is its normalization, while the edges are
contracted with the inverse of the pairing that the same trace defines. We
additionally allow a positive weight $v$ on every vertex.

\begin{proposition}
\label{prop:lattice}
On a connected closed surface the partition function does not depend on the division
into cells if and only if $t=vn$, and in this case $Z=(vn)^\chi$. The constant
$S_0=\log(vn)$ is equal to $\frac12\log[M_n:\mathbb{C}]$ if and only if $v=1$.
\end{proposition}

\begin{proof}
In the basis of the matrix units each face contributes a factor $t$ and each edge a
factor $1/t$, while one matrix index remains free at every vertex. Therefore,
\begin{equation}
Z=t^{F-E}(vn)^V=t^\chi\left(\frac{vn}{t}\right)^{V} .
\label{eq:cellweight}
\end{equation}
Since the division of an edge into two increases $V$ by one at fixed $\chi$, the
result is independent of the division only for $t=vn$. Finally, the index of the
scalars in $M_n$ is $n^2$, and thus $\frac12\log[M_n:\mathbb{C}]=\log n$.
\end{proof}

The vertex weight multiplies $Z$ by $v^\chi$ after $t$ has been adjusted, and thus it
is a local Euler counterterm, namely the lattice analogue of the GB coupling. In its
absence the invariance of the lattice fixes the normalization of the trace to $t=n$,
and the constant $S_0$ is one half of the logarithm of an index. In its presence
$S_0=\log n+\log v$, and the relation is lost, even if $v$ is a fixed number and not
an adjustable parameter. The choice $v=n^{-2}$ gives the same magnitude with the
opposite sign. Hence, the microscopic theory has to provide a trace without an
additional Euler weight in order to obtain the relation directly.

A theory in which the vertex weight has a definite origin is the gauge theory of a
finite group $G_f$ with $q$ elements. In this case the matrix algebra is replaced by
the group algebra, which is a sum of blocks, one for every irreducible representation
$\varrho$ with dimension $n_\varrho$, and the division by the volume of the gauge
group at every vertex gives $v=1/q$, which is not an additional choice. One then
finds
\begin{align}
Z_g&=\frac{|\mathrm{Hom}(\pi_1(\Sigma_g),G_f)|}{q}
=\sum_\varrho\left(\frac{n_\varrho}{q}\right)^{\chi} , \nonumber\\
\log Z&=(b_0-\chi)\log q \qquad (G_f~\mathrm{abelian}) ,
\label{eq:gaugesum}
\end{align}
where in the second line the surface can have $b_0$ connected components. For an
abelian group all the terms of the sum are equal, and the coefficient of $\chi$ is
$S_0=-\log q$. A handle increases $\log Z$ by $2\log q$, since each of its two cycles
can carry any of the $q$ holonomies. Moreover, there is a contribution $\log q$ for
every connected component. This term does not affect a handle, but it does affect the
merger of two horizons, as we will see in Sec.~\ref{sec:gravity}. For a nonabelian
group the terms of the sum are different and $\log Z$ is not linear in $\chi$.

In the abelian theory each block is one-dimensional and its own index is trivial,
although $|S_0|=\log q$. Thus, if this value is related to an index, the
corresponding inclusion concerns the holonomies of the handle and not the algebra of
the edges. Similarly, in a Hermitian matrix integral with $N\times N$ matrices the
graphs have weight $N^\chi$, with $\log N=\frac12\log[M_N:\mathbb{C}]$, in agreement
with Proposition~\ref{prop:lattice} for $v=1$. However, Jackiw-Teitelboim gravity
arises in the double-scaling limit~\cite{Saad:2019lba}, in which the parameter
$e^{S_0}$ is no longer the size of a matrix. In both cases the inclusion that
corresponds to a handle has to be constructed separately.
\subsection{The handle as an inclusion}
\label{subsec:handle}

The creation of a handle by an operator that acts on the horizon algebra is excluded
by hypothesis (iii) of Sec.~\ref{subsec:conjecture}, since the Euler characteristic
belongs to the center. In particular, if $p_\chi$ is the projection on the sector
with Euler characteristic $\chi$, every element $x$ of the algebra satisfies
$p_{\chi'}\,x\,p_\chi=0$ for $\chi'\neq\chi$. Hence, in order to define an
inclusion one has to specify which observables survive when the handle is added.

This can be done if the cross-section carries a modular topological field theory, as
it happens for isolated horizons in loop quantum gravity, whose boundary degrees of
freedom are described by a Chern-Simons theory~\cite{Ashtekar:1997yu}. Let $i$ label
the charges of such a theory, with quantum dimensions $d_i\geq1$ and total dimension
$\mathcal{D}^2=\sum_id_i^2$. The number of states on a surface of genus $g$ is given
by the Verlinde formula~\cite{Verlinde:1988sn}
\begin{equation}
\dim\mathcal{H}_g=\sum_i\left(\frac{\mathcal{D}^2}{d_i^2}\right)^{g-1} .
\label{eq:verlinde}
\end{equation}
If a handle is cut along one of its cycles, the surface acquires two punctures with
conjugate charges, and any charge is allowed. Thus, the addition of a handle
corresponds to the object
\begin{equation}
L=\bigoplus_i\,\bar{\imath}\otimes i ,
\label{eq:handleobject}
\end{equation}
and the states at genus $g$ are the ways in which $g$ copies of $L$ can fuse to the
vacuum. The charges can be represented by bimodules of a
factor~\cite{Hayashi:2000aa}, or equivalently by endomorphisms of a properly infinite
factor $\mathcal{R}$, and therefore $L$ is represented by an endomorphism $\rho_L$.
Since
the statistical dimension is additive and multiplicative, one
finds~\cite{Longo:1989tt,Longo:1994xe}
\begin{equation}
d(\rho_L)=\sum_id_i^2=\mathcal{D}^2 ,
\qquad
[\mathcal{R}:\rho_L(\mathcal{R})]=\mathcal{D}^4 .
\label{eq:handleindex}
\end{equation}
The endomorphism $\rho_L$ is reducible, and its dimension is a sum over all the
charges that can pass through the handle.

In order to compare this index with a trace, we construct an explicit model. Let
$\mathcal{A}$ be the type II$_\infty$ factor of Jackiw-Teitelboim gravity with
matter~\cite{Penington:2023dql}, with trace $\tau$, and let us add on the surface the
abelian gauge theory of Sec.~\ref{subsec:lattice} as a spectator. A surface of genus
$g$ has $2g$ independent holonomies, and we assume that all the operators on the
space that they span are observables. Then the algebra and its trace are
\begin{align}
\mathcal{A}_g&=\mathcal{A}\,\bar\otimes\,B\big(\ell^2(G_f^{\,2g})\big) , \nonumber\\
\tau_g&=q^{-1}\,\tau\otimes\mathrm{Tr} ,
\label{eq:register}
\end{align}
where the factor $q^{-1}$ is the gauge volume, so that the trace reproduces the
partition function~\eqref{eq:gaugesum}, namely
$\tau_g(p\otimes\mathbf{1})=Z_g\,\tau(p)$ for every finite projection $p$ of
$\mathcal{A}$. A handle adds two holonomies, and thus
$\mathcal{A}_{g+1}=\mathcal{A}_g\,\bar\otimes\,M_m$ with $m=q^2$. The inclusion
$\iota$ and the conditional expectation $E$, which averages over the new holonomies,
are
\begin{equation}
\iota(x)=x\otimes\mathbf{1} ,
\qquad
E(X)=\frac1m\,\iota\big((\mathrm{id}\otimes\mathrm{Tr}_m)X\big) .
\label{eq:handleE}
\end{equation}
The expectation $E$ preserves the trace $\tau_{g+1}$, and it has index $m^2$. This is
the minimal index, since if the $m$ states had different weights $p_j$ the index
would be $\sum_jp_j^{-1}\geq m^2$. Moreover, from Eq.~\eqref{eq:register} one has
$\tau_{g+1}(\iota(x))=m\,\tau_g(x)$. With $S_0=-\log q$ and $\Delta\chi=-2$ we obtain
\begin{align}
\tau_{g+1}(\iota(x))&=e^{S_0\Delta\chi}\,\tau_g(x) , \nonumber\\
S_0\Delta\chi&=2\log q=\tfrac12\log[\mathcal{A}_{g+1}:\iota(\mathcal{A}_g)] .
\label{eq:tracemodel}
\end{align}
This is Eq.~\eqref{eq:H2}, and here it is a result and not a hypothesis. The entropy
increases by the same amount $2\log q$ if the new holonomies are in the maximally
mixed state. The result also agrees with Eq.~\eqref{eq:handleindex}, since the states
of the $2g$ holonomies are those of a theory with $q^2$ charges of unit dimension,
for which $\mathcal{D}^2=q^2$.

If only one of the two holonomies of the handle is added, the index is $q^2$ and the
half-logarithm gives $\log q$, which is half of the required cost. Similarly, for a
general theory the Longo-Rehren inclusion has index
$\mathcal{D}^2$~\cite{Longo:1994xe}, while the image of its canonical endomorphism
has index $\mathcal{D}^4$, as does the analogous inclusion for the Drinfeld
center~\cite{Muger:2001qd}. A rescaling of the trace by a canonical endomorphism has
also been found for crossed products~\cite{Tu:2026transport}.

The gauge theory is a spectator, and the gravitational factor can still carry its own
Euler weight. If all the traces are multiplied by $e^{s\chi}$, the factor in
Eq.~\eqref{eq:tracemodel} is multiplied by $e^{-2s}$, while the inclusion and its
index remain the same. For this reason both the trace and the inclusion have to be
specified before the comparison. Additionally, if only the functions of the
holonomies were observables, and not all the operators, the algebra would have a
center. Thus, the model shows that the conjecture can be realized together with a
type II trace, although it does not derive the inclusion from the gravitational
constraints.

\subsection{Genus-independent handle cost and coupling quantization}
\label{subsec:spectrum}

The Euler characteristic changes by $-2$ for every handle, no matter how many handles
the surface already has. Hence, if the cost of a handle is to be described by the GB
term, it has to be the same at every genus. For the Fibonacci theory, which has two
charges with $d_i=1$ and $d_i=(1+\sqrt5)/2$, Eq.~\eqref{eq:verlinde} gives
$\dim\mathcal{H}_g=1$, $2$, $5$, $15$ and $50$ for $g=0,\dots,4$. The theories in
which the cost is constant can be found in general.

\begin{proposition}
\label{prop:pointed}
In a unitary modular theory $\log\dim\mathcal{H}_g$ is a linear function of $\chi$ on
connected surfaces if and only if all charges have $d_i=1$. The equality of the costs
of two successive handles is sufficient.
\end{proposition}

\begin{proof}
Let $x_i=\mathcal{D}^2/d_i^2$, so that $H_g\equiv\dim\mathcal{H}_g=\sum_ix_i^{g-1}$.
Then
\begin{equation}
H_gH_{g+2}-H_{g+1}^2=\sum_{i<j}(x_ix_j)^{g-1}(x_i-x_j)^2 .
\label{eq:variance}
\end{equation}
If two successive costs are equal the left-hand side vanishes, and since all the
terms on the right are nonnegative, all $x_i$ coincide. The vacuum has $d_i=1$, and
therefore every charge has $d_i=1$. Conversely, in this case $H_g=(\mathcal{D}^2)^g$.
\end{proof}

Theories of this kind are called pointed. Their charges form a finite abelian group
$\Gamma$ under fusion, and thus $\mathcal{D}^2=|\Gamma|$ is a positive integer and a
handle costs exactly $\log|\Gamma|$. For a surface with $b_0$ components one has
$\log\dim\mathcal{H}=(b_0-\chi/2)\log|\Gamma|$, with an additional term for each
component.

For all the other theories the cost increases with the genus and converges
exponentially to $\log\mathcal{D}^2$.
If the GB term describes the entire state-count cost of every handle, the theory on
the cross-section is pointed, and the index in Eq.~\eqref{eq:H2} is $|\Gamma|^2$.
On the other hand, if it describes only horizons
with a large number of handles, $d=\mathcal{D}^2$ can be a noninteger number, as for
instance $\mathcal{D}^2\simeq3.62$ for the Fibonacci theory. We adopt the first
reading, since the GB term makes no distinction between the first handle and the last
one.

In both cases the spectrum of Eq.~\eqref{eq:jones} is reduced. Since the vacuum
contributes one to $\mathcal{D}^2$ and any other charge contributes at least one, a
nontrivial theory has $\mathcal{D}^2\geq2$~\cite{Etingof:2002fus}. Hence, the
nontrivial discrete values of Jones below $d=2$ are excluded. In the first reading
$d=|\Gamma|$, and Eq.~\eqref{eq:alphaquant} becomes
\begin{equation}
|\alpha(\mu_\star)|=\frac{\lp^2}{4\pi}\log|\Gamma| ,
\qquad
|\lambda(\mu_\star)|=\frac{\log|\Gamma|}{64\pi^2} ,
\label{eq:alphaint}
\end{equation}
with $|\Gamma|$ a positive integer. These integers originate from the requirement
that all handles have the same cost, and not from the theorem of Jones. The smallest
nontrivial value is $|\lambda(\mu_\star)|\simeq1.10\times10^{-3}$.

Hence, at the scale of the transition the GB coupling is quantized if the matching
value is assigned to the coupling, the relative normalization of the traces contains
no additional independent Euler term, and the horizon carries a pointed theory with a
fixed group $\Gamma$, on which a handle acts as in Sec.~\ref{subsec:handle}.    A
value of $\lambda(\mu_\star)$ outside this set would exclude this realization,
although the general conjecture could still hold. The remaining step is to establish
these conditions for gravitational horizons.

%=====================================================================
\section{Horizons, boundaries and cosmology}
\label{sec:gravity}
%=====================================================================

In this section we examine whether gravity provides the conditions that we found, and
which observations could distinguish the possible answers.

\subsection{The state count of isolated horizons}
\label{subsec:count}

In loop quantum gravity the degrees of freedom of an isolated horizon are described
by a Chern-Simons theory of level $k$ on the cross-section, with punctures at the
points where the edges of the bulk spin network cross
it~\cite{Ashtekar:1997yu,Engle:2010kt}. For punctures with labels $a_1,\dots,a_n$ the
generalization of Eq.~\eqref{eq:verlinde} is
\begin{equation}
\dim\mathcal{H}_{g;\vec
a}=\sum_i\left(\frac{\mathcal{D}^2}{d_i^2}\right)^{g-1}\prod_{j=1}^{n}\frac{S_{a_ji}}
{S_{0i}} ,
\label{eq:verlpunct}
\end{equation}
where $S_{ab}$ is the modular matrix of the theory and $i=0$ denotes the vacuum.

In the abelian case, namely for the group $U(1)$ at level $k$, all the $k$ charges
have $d_i=1$. One finds $\dim\mathcal{H}_{g;\vec a}=k^g$ if the total charge of the
punctures vanishes modulo $k$, and zero otherwise. The condition on the charge is the
same at every genus, because the holonomies around the two cycles of a handle
commute. Therefore, at fixed level
\begin{equation}
\Delta S=\log\frac{\dim\mathcal{H}_{g+1;\vec a}}{\dim\mathcal{H}_{g;\vec a}}=\log k ,
\label{eq:countresult}
\end{equation}
for every genus and for every allowed set of punctures. This is the cost of
Sec.~\ref{subsec:spectrum} with $|\Gamma|=k$.

For the group $SU(2)$ the cost depends on the punctures, even if the area is the
same. For instance, at $k=6$ two punctures of spin three and eight punctures of spin
one half have equal area, however the addition of a handle to the sphere changes the
number of states from $1$ to $7$ in the first case and from $14$ to $304$ in the
second. If there are many punctures of spin one half this dependence disappears
exponentially fast, and the cost approaches $\log\mathcal{D}^2$, with
$\mathcal{D}^2=(k+2)/[2\sin^2(\pi/(k+2))]$, which in general is not an integer. The
conditions for this limit are given in Appendix~\ref{app:count}.

Nevertheless, in the original construction for a spherical horizon the level is
determined by the area, namely $k=A/4\pi\gamma\lp^2$, where $\gamma$ is the
Barbero-Immirzi parameter~\cite{Ashtekar:1997yu,Ashtekar:2000eq}. For $\gamma=0.2375$
this gives $\log k\simeq282$ for the Hubble horizon. In this case the cost of a
handle is a logarithm of the area and not a constant of the theory.

Moreover, for a cross-section of constant curvature the Gauss-Bonnet theorem gives a
total flux proportional to $g-1$, and if the unit of boundary charge is the same as
on the sphere, the level becomes \cite{Kloster:2007hz}
\begin{equation}
k_g=\frac{1}{|g-1|}\,\frac{A}{4\pi\gamma\lp^2} ,
\qquad g\neq1 .
\label{eq:poneflux}
\end{equation}
For the torus the flux vanishes and the level cannot be determined from this
relation.  From
$\dim\mathcal{H}_{g;\vec a}=k_g^{\,g}$ we obtain, for punctures satisfying the charge
condition at both genera, namely
\begin{equation}
S_{g+1}-S_g=(g+1)\log k_{g+1}-g\log k_g ,
\label{eq:poneadj}
\end{equation}
which is not independent of $g$. For example, if $A/4\pi\gamma\lp^2=18$ the number of
states between genus three and four is multiplied by $6^4/9^3=16/9$, which is not
even an integer.

The value of the logarithm depends on the counting rule as well. If one keeps the
charge condition and both cycles of every handle, the difference between genus two
and the sphere is $2\log k$. On the other hand, in the treatment of higher-genus
horizons of Ref.~\cite{Kloster:2007hz} the charge condition is removed for $g=2$ and
the handles contribute one factor of $k$, and in this case we find
\begin{equation}
S_{g=2}-S_{g=0}=\tfrac32\log\frac{A}{\lp^2}+O(1) .
\label{eq:kbdcount}
\end{equation}
The additional one half is the known cost of the charge condition on the
sphere~\cite{Domagala:2004jt,Meissner:2004ju}. However, the removal of this condition
does not follow from abelian Chern-Simons theory. Similarly, for $SU(2)$ with both
the level and the number of punctures proportional to the area, the successive
handles cost $2$, $\frac52$ and $3$ times $\log(A/\lp^2)$, with the last value
repeated at every higher genus. The proofs are given in Appendix~\ref{app:count}.

There is also the possibility that the level is a coupling constant. In the $SU(2)$
formulation of static isolated horizons it has been proposed that $k$ is independent
of the area~\cite{Perez:2010pq}, while for the self-dual boundary condition of Smolin
it is determined by the cosmological constant and a CP-breaking
phase~\cite{Smolin:1995vq}. An analogous area-independent prescription for the
abelian theory remains to be established.
 If such a level remains
the same when a handle is added, Eq.~\eqref{eq:countresult} holds at every genus for
the abelian theory, and the GB coupling is quantized according to
Eq.~\eqref{eq:alphaint} under the assumptions of Sec.~\ref{subsec:spectrum}. In order
to establish whether the level is a coupling constant, one needs the symplectic form
of a horizon with handles, including the global degrees of freedom of its connection,
and to our knowledge it has not been derived in a form that determines the level.

\subsection{Components, mergers and the boundary theory}
\label{subsec:mergers}

The theorems on the topology of horizons exclude handles for stationary black holes
in asymptotically flat space, under their usual
hypotheses~\cite{Hawking:1971vc,Galloway:2005mf}. When two spherical horizons merge
into one spherical horizon, the Euler characteristic changes by $\Delta\chi=-2$,
exactly as for a handle. Therefore, if one assumes that the coarse-grained entropy of
the apparent horizon~\cite{Engelhardt:2017aux} is given by the Wald entropy before
and after the merger, the GB term contributes at the matching scale
\begin{equation}
\Delta S_{\rm merger}=-2\,\mathcal{S}_{\rm top}(\mu_\star)=\log|\Gamma| ,
\label{eq:merger}
\end{equation}
where for the last equality we assumed a negative $\alpha$ and the pointed theories
of Sec.~\ref{subsec:spectrum}.

A microscopic theory does not necessarily agree with this result, even if it gives
the correct cost for a handle. For a closed surface $\chi=2b_0-b_1$, where $b_0$ is
the number of components and $b_1$ the number of independent cycles. A handle
increases $b_1$ by two, while a merger without additional handles decreases $b_0$ by
one and leaves $b_1$ unchanged. In Table~\ref{tab:merger} we compare the Euler term,
the logarithm of the partition function of Eq.~\eqref{eq:gaugesum} and the logarithm
of the number of states, for the abelian gauge theory with $q$ elements, for which
$|\Gamma|=q^2$. All of them give $2\log q$ for a handle, however for a merger they
give $2\log q$, $\log q$ and zero respectively.

\begin{table}[t]
\caption{Three quantities that agree for a handle and differ for a merger, in units
of $\log q$, for the gauge theory of an abelian group with $q$ elements.}
\label{tab:merger}
\begin{ruledtabular}
\begin{tabular}{lcccc}
 & dependence & sphere & handle & merger \\
\hline
Euler term & $b_1-2b_0$ & $-2$ & $2$ & $2$ \\
$\log Z$ & $b_1-b_0$ & $-1$ & $2$ & $1$ \\
$\log\dim\mathcal{H}$ & $b_1$ & $0$ & $2$ & $0$ \\
\end{tabular}
\end{ruledtabular}
\end{table}

The difference is a multiple of $b_0$, and it cannot be absorbed in a gravitational
coupling, since the number of components is not the integral of a local density. One
could look for its origin in the edge modes that appear when a gauge theory is
divided by a surface, although their entropy depends on the choice of the
algebra~\cite{Donnelly:edge2012,Casini:edge2014,Donnelly:edge2015}.

For theories that are not pointed, if both genera are large the merger cost
approaches $\log(\mathcal{D}^2/n_1)$, where $n_1$ is the number of charges with
$d_i=1$. For $n_1=1$ this approaches the cost of a handle, however the merger of two
spherical horizons still costs nothing. Similarly, for the toric code with a fixed
number of edges, the entropy of large surfaces contains a term proportional to
$\chi$, as we show in Appendix~\ref{app:thermal}, and thus a merger costs exactly as
much as a handle. Nevertheless, the coefficient of this term depends on the
temperature.

For positive $\alpha$ the GB term decreases the entropy in a merger, and requiring
the second law gives an upper bound from GW150914~\cite{Chakravarti:2022zeq}, while
the analysis has been extended to black holes with scalar
hair~\cite{Chakravarti:2024ncc}. On the other hand, it has been argued that there is
no violation of the second law within the regime of validity of the effective
theory~\cite{Chatterjee:2013daa}. These bounds are far above the Planckian values of
Eq.~\eqref{eq:alphaint}, and hence for the latter the merger is a theoretical test
and not an observational one.

In asymptotically anti-de Sitter space there are black holes with horizons of any
genus~\cite{Birmingham:1998nr}, and for $g>1$ their entropy is
\begin{equation}
S=\frac{\pi(g-1)}{G}\left(r_h^2-4\alpha\right) ,
\label{eq:Sads}
\end{equation}
where $r_h$ is the horizon radius. For the special value $\alpha=L^2/4$, with $L$ the
anti-de Sitter radius, the same entropy was obtained in~\cite{Wald:2026irt}. For a
Planckian coupling the GB term is of order one, while the area term is of order
$L^2/G$. After the subtraction of the area term, of the running between $\mu_\star$
and $1/L$ and of the other finite terms of the same order, the remaining entropy
contribution in the dual conformal field theory should be
\begin{equation}
\Delta S=-\tfrac12\log|\Gamma|\,\chi(\Sigma_g) .
\label{eq:cftpredict}
\end{equation}

Let us add to any three-dimensional conformal field theory a decoupled $\mathbb{Z}_q$
gauge theory. The free energy on $S^3$ increases by $\log q$, and the thermal entropy
at genus $g$ increases by $2g\log q$. However, Eq.~\eqref{eq:cftpredict} requires
$(2g-2)\log q$. The two differ by $2\log q$, which is again the contribution of one
component. A GB term with a free coupling has also been used in the holographic
description of gapped theories, where it reproduces the topological entanglement
entropy with $\mathcal{S}_{\rm top}=-\log\mathcal{D}$~\cite{Parnachev:2015nca}, but
in that case the value is an input. A theory that assigns the same entropy to a
handle and to a merger, with a coefficient that does not depend on the temperature,
remains to be found.

\subsection{Cosmological consequences}
\label{subsec:cosmology}

If the topology of the cosmological horizon changes with time, the GB term could
contribute to dark energy, as in the models that we mentioned in the Introduction.
For the static patch of de Sitter space with an observer the algebra is of type
II$_1$ and it has a state of maximal entropy~\cite{Chandrasekaran:2022cip}. If we
identify this maximal entropy with $3\pi/G\Lambda_{\rm eff}$ and we add the
contribution of Eq.~\eqref{eq:Stop} to the entropy $3\pi/G\Lambda_0$ of the reference
patch, we obtain
\begin{equation}
\Lambda_{\rm eff}=\frac{\Lambda_0}{1+\frac23\,\alpha\chi\Lambda_0} .
\label{eq:Leff}
\end{equation}
This relation connects the cosmological constant with the number of available
states~\cite{Susskind:1998dq,Bousso:2000nf,Padmanabhan:2012ik,Padmanabhan:2013hqa},
under the assumption that the static patch construction extends to other topologies.

Let the horizon have $N$ handles, so that $\chi=2-2N$, and let $f$ be the fraction of
the reference entropy $S_{\rm dS}=3\pi/G\Lambda_0$ that they contribute.
For negative $\alpha$, using the matching value, every handle contributes $\log d$,
and thus one needs
\begin{equation}
N=\frac{f}{\log d}\,S_{\rm dS} .
\label{eq:Nreq}
\end{equation}
For the Hubble horizon $S_{\rm dS}\simeq2.25\times10^{122}$, and for $d=2$ and
$f=0.1$ we find $N\simeq3.3\times10^{121}$, namely one handle for every $28$ Planck
areas. Using instead the cost $\log k\simeq282$ of Sec.~\ref{subsec:count}, or
assigning to every handle the running of Sec.~\ref{subsec:running} down to the Hubble
scale, we obtain $N\simeq8.0\times10^{118}$ and $1.9\times10^{118}$, respectively. In
all cases a Planckian coupling affects the expansion only if the horizon has a
foam-like structure close to the Planck scale.

In a sum over topologies the GB term assigns to a handle the weight
$e^{-4\pi\alpha/G}$, which is equal to $1/d$ for positive $\alpha$ and to $d$ for
negative $\alpha$. If a cell of one Planck area can have at most one handle, and $y$
is the weight due to the rest of the action and to the measure, the occupied fraction
for negative $\alpha$ is $yd/(1+yd)$. For $d=2$ the fraction that Eq.~\eqref{eq:Nreq}
requires is $0.036$, while $y=1$ gives $2/3$. Hence, the index determines the entropy
of a handle and not the abundance of the handles.

If $N$ is constant the GB term is a constant too, while if $N$ is proportional to the
area it only changes the effective value of $G$. A dynamical dark energy requires a
different law, such as a constant rate of topology change per unit four-volume, as in
the topological dark energy
models~\cite{Tsilioukas:2023tdw,Tsilioukas:2024seh,Anagnostopoulos:2025tax,
Tsilioukas:2026gvy}. The creation of a handle increases the GB entropy for
$\alpha<0$. However, a change of the area can compensate the GB term, while the local
forms of the second law for dynamical
horizons~\cite{Shajiee:2025cxl,Shajiee:2026who,Shajiee:2026pbf} would have to be
extended in order to include a change of topology.

\begin{figure}[ht!]
\includegraphics[width=\columnwidth]{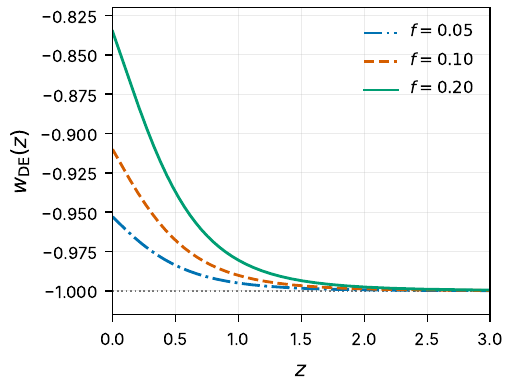}
\caption{{\it{The dark energy equation of state of Eq.~\eqref{eq:wlambda} for
negative $\alpha$ and for a constant rate of topology change per unit four-volume, if
the dark energy density follows Eq.~\eqref{eq:Leff}. The parameter $f$ is the present
contribution of the handles in units of the reference entropy.}}}
\label{fig:wz}
\end{figure}

Even for negative $\alpha$ the sign of $1+w$ is not determined, where $w$ is the dark
energy equation-of-state parameter.   If the expansion is
governed by a fixed $\Lambda_0$, there is no dynamical dark energy. If the total
entropy is fixed, the area has to decrease as handles are created, the density
increases and $w<-1$. Finally, if the density of dark energy follows $\Lambda_{\rm
eff}$ of Eq.~\eqref{eq:Leff}, it decreases and $w>-1$. In the last case, assuming a
separately conserved dark energy sector, for $N\gg1$ and with $n(a)$ the number of
handles normalized to its present value, we find
\begin{equation}
w(a)=-1+\frac{f}{3}\,\frac{a\,n'(a)}{1+f\,n(a)} ,
\label{eq:wlambda}
\end{equation}
where $f$ is the present fraction, $a=1/(1+z)$ is the scale factor normalized to
unity today, $z$ is the redshift, and the prime denotes differentiation with respect
to $a$. For a constant rate one has
$\dd N/\dd\ln a\propto H^{-4}$, where $H$ is the Hubble parameter, and using a flat
   $\Lambda$CDM background with present matter density parameter $\Omega_m=0.31$ as
an approximation, this gives
\begin{equation}
n(a)=\frac{I(a)}{I(1)} ,
\qquad
I(a)=\log(1+u)-\frac{u}{1+u} ,
\label{eq:nintegral}
\end{equation}
with $u=(1-\Omega_m)a^3/\Omega_m$. As we show in Fig.~\ref{fig:wz}, dark energy
behaves as a cosmological constant at early times, with $w(1)=-0.953$, $-0.910$ and
$-0.835$ for $f=0.05$, $0.10$ and $0.20$, respectively.

Recent observations are usually expressed in terms of
$w_0+w_a(1-a)$~\cite{DESI:2025zgx}, and the conclusions depend on the combination of
the data~\cite{WangMota:2025}. Projecting our curve for $f=0.20$ on this form for
$0\leq z\leq2$, we obtain $w_0=-0.847$ and $w_a=-0.248$, and the fitted line crosses
$w=-1$ at $z\simeq1.6$, although the curve itself never does. Thus, a crossing in
this parametrization would not exclude the model. The above analysis does not predict
the density of dark energy, since the rate and the response of the expansion are
assumptions.

%=====================================================================
\section{Conclusions}
\label{sec:conclusions}
%=====================================================================

The GB coupling does not affect the field equations in four dimensions, but it does
appear in the entropy of a horizon, where, under the hypotheses of
Ref.~\cite{paperA}, it enters the normalization of the trace of the horizon algebra.
In this work we examined whether its value can be fixed by an index, namely the index
of the inclusion that corresponds to the addition of a handle.

This is possible under three conditions. Firstly, the relative normalization of the
traces must not contain an additional independent Euler term, since otherwise the
relation with the index is lost even in a lattice theory. Secondly, within unitary
modular theories, the horizon has to carry a pointed theory with a fixed group
$\Gamma$, because only in this case all handles have the same cost. Finally, the
comparison has to be made at the scale of the transition, since for the illustrative
spectrum considered here the running down to the Hubble scale exceeds the smallest
nontrivial matching value by three orders of magnitude. When these conditions hold
and the matching value is assigned to the coupling, one obtains
$|\alpha|=(\lp^2/4\pi)\log|\Gamma|$, and we constructed a model with a type II trace
in which the relation between the trace normalization and the index is exact. In this
model, however, the theory that carries the index is a spectator.

On the other hand, we found no general principle that could replace the microscopic
theory. The stationarity of the action under surgery, the thermodynamics of local
degrees of freedom and the existence of a canonical trace all leave the coupling
free. In loop quantum gravity the abelian count gives the required integer if the
level is a coupling constant, while if the level is determined by the area the cost
of a handle is a logarithm of the area that depends on the genus. Moreover, the cost
of a handle is not sufficient, since the state count of the abelian theories agrees
with the GB term for a handle and disagrees with it for a merger. Hence, black-hole
mergers provide an independent theoretical test of the microscopic origin of the GB
entropy.

The quantization of the GB coupling in gravity therefore remains a conjecture,
although one that can fail in definite ways. A value at the scale of the transition
outside the set of Eq.~\eqref{eq:alphaint} would exclude the pointed realization
considered here, while a value corresponding to an index in a gap of
Eq.~\eqref{eq:jones} would exclude the conjectured relation with the index itself. In
anti-de Sitter space the same number can be sought in the dual field theory. In
cosmology, a true crossing of $w=-1$ would exclude the evolution of
Fig.~\ref{fig:wz}, although not the conjecture.

It would be interesting to derive the symplectic form of a horizon with handles,
which would determine the level, and to look for a theory in which a merger costs as
much as a handle, with a temperature-independent coefficient. Additionally, one could
examine whether the spectator of our model can be replaced by the edge modes of
gravity itself. These studies extend beyond the scope of this work. If the level
turns out to be a coupling and the remaining conditions are satisfied, a single
integer would determine the magnitude of the contribution of every handle to the
entropy of every horizon.

\begin{acknowledgments}
The authors would like to acknowledge the contribution of the LISA CosWG, and of COST Actions CA21136 ``Addressing observational tensions in cosmology with systematics and fundamental physics (CosmoVerse)'', CA21106 ``COSMIC WISPers in the Dark Universe: Theory, astrophysics and experiments (CosmicWISPers)'', and CA23130 ``Bridging high and low energies in search of quantum gravity (BridgeQG)''.
\end{acknowledgments}

\appendix%=====================================================================
\section{The illustrative spectrum}
\label{app:spectrum}
%=====================================================================

For the numerical values of Sec.~\ref{subsec:running} we use the free-field
coefficients~\cite{Duff:1993wm}
\begin{equation}
a=\frac{1}{360}\left(N_s+11N_f+62N_v\right) ,
\label{eq:afree}
\end{equation}
where $N_s$, $N_f$ and $N_v$ are the numbers of real scalars, Dirac fermions and
vectors. Every field contributes to $R$ from its mass threshold up to
$\mu_\star=1.22\times10^{19}$ GeV,
with lower limit given by the present Hubble parameter $H_0=1.44\times10^{-42}$ GeV.
We
consider three Weyl neutrinos of mass $0.05$ eV, the charged leptons, common
thresholds of $1$ GeV for the quarks and $0.2$ GeV for the gluons, three pions
between $0.135$ and $0.2$ GeV, weak bosons at $91$ GeV and four real Higgs components
at $125$ GeV. The results are shown in Table~\ref{tab:running}.

\begin{table}[ht!]
\caption{Contributions to the logarithm $R$ of Eq.~\eqref{eq:Rdef} between the Planck
and the Hubble scale.}
\label{tab:running}
\begin{ruledtabular}
\begin{tabular}{lccc}
fields & $a$ & e-folds & $R$ \\
\hline
graviton & $1.178$ & $140.3$ & $330.5$ \\
photon & $0.172$ & $140.3$ & $48.3$ \\
gluons & $1.378$ & $45.6$ & $125.5$ \\
quarks & $0.550$ & $43.9$ & $48.3$ \\
$W$, $Z$ & $0.517$ & $39.4$ & $40.8$ \\
leptons, Higgs, pions & & & $15.7$ \\
\hline
total & & & $609.1$ \\
\end{tabular}
\end{ruledtabular}
\end{table}

The graviton coefficient $424/360$ is an assumption, since the logarithm of a
spin-two field on a given background is not a universal anomaly. Without it we obtain
$R\simeq279$. The thresholds and the treatment of confinement are estimates, while
interactions and finite matching terms are omitted. All contributions have the same
sign.

%=====================================================================
\section{Estimates for the state count}
\label{app:count}
%=====================================================================

In this Appendix we provide the technical details of the state counting
discussed in Sec.~\ref{subsec:count}, distinguishing between a fixed
Chern-Simons level and one proportional to the area.

\emph{Fixed level.} For $SU(2)$ at level $k$ let $K=k+2$ and $\theta_m=\pi m/K$, and
let the label $a_j$ of a puncture be twice its spin. Then Eq.~\eqref{eq:verlpunct}
becomes
\begin{equation}
\dim\mathcal{H}_{g;\vec
a}=\sum_{m=1}^{K-1}\left(\frac{K}{2\sin^2\theta_m}\right)^{g-1}
 \times\prod_{j}\frac{\sin[(a_j+1)\theta_m]}{\sin\theta_m} .
\label{eq:su2count}
\end{equation}
The terms $m=1$ and $m=K-1$ are equal if $\sum_ja_j$ is even, while for odd sum the
dimension vanishes. Every puncture of spin one half suppresses the intermediate terms
relative to the endpoints by a factor at most $\max_{2\leq m\leq
K-2}|\cos\theta_m|/\cos\theta_1<1$. Hence, if a finite fraction of the punctures has
spin one half, the cost of a handle converges exponentially to $\log\mathcal{D}^2$,
with $\mathcal{D}^2=K/(2\sin^2\theta_1)$.

\emph{Level proportional to the area.} Let $C$ and $C_0$ denote the number of ordered
puncture lists in a fixed area window, without and with the condition of vanishing
charge modulo $k$, respectively. With the rule of Ref.~\cite{Kloster:2007hz} one has
$S_{g=2}-S_{g=0}=\log k+\log(C/C_0)$. A puncture of spin $j$ has area
$u_j=8\pi\gamma\lp^2\sqrt{j(j+1)}$ and $w_j$ states. Drawing independent punctures
with probabilities $w_je^{-su_j}$, where $\sum_jw_je^{-su_j}=1$, and with uniform
projections, every list in the window has probability $e^{-sA}$ up to bounded
factors. The probability of reaching the window is bounded below, since the steps
$2u_{1/2}$ and $u_1$ have irrational ratio. The number of spin-one-half punctures is
proportional to $A$, apart from exponentially rare lists, and the binomial
distribution gives a charge cancellation probability of order $A^{-1/2}$ for residual
charges of order $\sqrt{A}$. Since $k\propto A$, only a bounded number of charge
multiples can appear. Hence, $C/C_0$ is proportional to $\sqrt{A}$ up to bounded
factors, yielding Eq.~\eqref{eq:kbdcount}. A numerical count up to $A=800\,\lp^2$
gives the slope $1.49$.

For $SU(2)$ let $n$ be the number of punctures, with bounded positive labels and even
sum, and let $\sigma^2=\frac13\sum_ja_j(a_j+2)$. If $n$ and $K/\sigma$ tend to
infinity, one finds
\begin{equation}
\frac{\dim\mathcal{H}_{g;\vec a}}{\prod_j(a_j+1)}\simeq
\begin{cases}
2\sqrt{2/\pi}\;\sigma^{-3} , & g=0 ,\\
K\sqrt{2/\pi}\;\sigma^{-1} , & g=1 ,\\
2\zeta(2g-2)\left(\dfrac{K^3}{2\pi^2}\right)^{g-1} , & g\geq2 ,
\end{cases}
\label{eq:ponelimit}
\end{equation}
where $\zeta$ is the Riemann zeta function.
The normalized product in Eq.~\eqref{eq:su2count} is Gaussian near the endpoints,
with factor $e^{-\sigma^2\theta_m^2/2}$ near $\theta_m=0$. For $g=0,1$ the sum
becomes a Gaussian integral, while for $g\geq2$ it is dominated by finite distances
from the endpoints. If $k,n\propto A$, the successive handles cost $2$, $\frac52$ and
$3$ times $\log(A/\lp^2)$. The first line reproduces the known logarithmic correction
of the spherical horizon~\cite{Kaul:2000kf}.

\emph{The level for the real connection.} In the $SU(2)$ formulation the extrinsic
curvature contributes through a constant $c$, which depends on the normalization of
the null normals. In the conventions of Ref.~\cite{Engle:2010kt} the level becomes
\begin{equation}
k=\frac{A}{4\pi\gamma\lp^2\,|Q_g|} ,
\qquad
Q_g=2(1-g)-(1+\gamma^2)\,c ,
\label{eq:poneQ}
\end{equation}
if the symplectic form is normalized as on the sphere, where $c=1$ gives
$Q_0=1-\gamma^2$. For higher genus the constant $c$ and the contribution of the
global degrees of freedom have to be derived.
%=====================================================================
\section{Local thermodynamics and the toric code}
\label{app:thermal}
%=====================================================================
In this Appendix we provide the technical details of the thermodynamic
arguments of Secs.~\ref{subsec:nogo} and~\ref{subsec:mergers},
concerning local degrees of freedom and the toric code.

\begin{lemma}
\label{lem:local}
Let two lattices with $N$ sites, bounded degree and bounded finite-range interactions
coincide outside a region of bounded size. If for every additive observable $B$ with
bounded finite-range terms the function $p_N(t)=N^{-1}\log\mathrm{Tr}\,e^{-\beta
H+tB}$
of the first lattice, where $\beta$ is the inverse temperature and $H$ is the
Hamiltonian, has a limit which is differentiable at $t=0$, the thermal
states of the two lattices have the same densities in the limit $N\to\infty$.
\end{lemma}

\begin{proof}
From the Gibbs variational principle $N|\Delta p_N(t)|\leq\beta\|\Delta
H\|+|t|\,\|\Delta B\|$. Since the operator differences have bounded norm, the two
functions have the same limit. By convexity and differentiability their derivatives
at $t=0$, which are the densities, have the same limit too.
\end{proof}
The differentiability excludes the coexistence of phases, where even a local change
can be visible.

In the toric code~\cite{Kitaev:1997wr} on a surface of genus $g$ with $V$ vertices
and $F$ faces, every configuration of excitations has degeneracy $2^{2g}$, and thus
\begin{align}
Z_g(\beta)&=2^{2g}\,z(V)\,z(F) , \nonumber\\
z(n)&=\tfrac12\left[(2\cosh\beta J)^n+(2\sinh\beta J)^n\right] ,
\label{eq:toricZ}
\end{align}
where $J$ is the energy scale of the model. At fixed $V$ and $F$ a handle increases
the entropy by $\log4=\log\mathcal{D}^2$ at every temperature, whereas the
topological entanglement entropy decreases at finite
temperature~\cite{Castelnovo:2007qi}. If instead the area counts the edges, their
number is $E=V+F-\chi$, and for large components at nonzero temperature the entropy
becomes
\begin{equation}
S=E\,s(\beta J)-\chi\left[\log2-s(\beta J)\right] ,
\label{eq:toricS}
\end{equation}
where $s(x)=\log(2\cosh x)-x\tanh x$. Hence, a handle and a merger have the same
cost, which vanishes at high temperature and tends to $\log4$ at low temperature. If
the temperature is set to zero before the limit of large size, the merger costs
nothing.

\bibliography{refs}
\end{document}